\documentclass[preprint,12pt]{elsarticle}

\usepackage[a4paper,margin=22mm]{geometry}
\usepackage[T1]{fontenc}
\usepackage[utf8]{inputenc}
\usepackage{amsmath}
\usepackage{graphicx}
\usepackage{array}
\usepackage{booktabs}
\usepackage{siunitx}
\usepackage{url}
\usepackage{xcolor}
\newcommand{\pend}[1]{\textcolor{red}{\textbf{[pending: #1]}}}

\journal{Computational Materials Science}
\begin{document}
\begin{frontmatter}

\title{Hydrogen solution energy in bct V--Fe hydrides: the role of local Fe
coordination and magnetic state}

\author{Xin Xiao\corref{cor1}}
\address{School of Electronic Technology and Engineering, Shanghai Technical
Institute of Electronics and Information, Shanghai 201411, China}
\cortext[cor1]{Corresponding author.}

\begin{abstract}
Substitutional Fe shifts the $\beta_1$--$\beta_2$ plateau of vanadium hydride,
but its microscopic origin has remained inaccessible because earlier supercell
comparisons changed composition, hydrogen order and lattice metric at once.
Here we isolate the Fe contribution with three 48-atom bct V$_2$H cells that
share one identical H sublattice and differ only in the arrangement of the two
Fe atoms, which occupy 6.25\% of the metal sublattice (4.17~at.\% of all
atoms): Fe-free, an isolated pair at 6.00~\AA, and a nearest-neighbour pair at
2.69~\AA. The solution energy $F=E-TS$ rises from $-0.3311$ to
$-0.2865$~eV/H in two steps of $+22.2$ and $+22.4$~meV/H. The steps are equal
only for $F=E-TS$; for $E=F+TS$ they differ by 5.2~meV/H, and the second step
also changes the Fe--H coordination from two axial to four in-plane H. The Fe
moment grows from 1.56 to 1.76/1.91~$\mu_B$ as the Fe--Fe contact shortens,
while collinear coupling is significant only at 2.69~\AA\ (44.7~meV/cell) and
drops to 10~meV/cell at 6.00~\AA. Deformation densities and the electron localization
function show a local, anisotropic perturbation confined to the first Fe--H
shell, with no evidence of covalent H--H bonding. PBE PAW/ultrasoft calculations
at 80/700~Ry on a $4\times4\times2$ mesh are $k$-converged to 1~meV/atom
($0.7$~meV/atom for the Fe-containing cells); absolute energies carry a
0.03~eV offset that cancels in the reported differences.
\end{abstract}

\begin{keyword}
vanadium hydride \sep Fe alloying \sep hydrogen solution energy \sep
first-principles \sep site-resolved magnetism
\end{keyword}

\end{frontmatter}

\section{Introduction}
Vanadium-based body-centred-cubic (bcc) alloys are among the reference
room-temperature hydrogen storage materials, and their hydrides have been
studied for decades \cite{kumar2017,kong2024,reilly1970,kirchheim2014}. The practical
quantity is the plateau pressure of the $\beta$--$\beta_1$ two-phase region,
which sets the operating temperature and which is tuned by substituting the
metal sublattice \cite{okamoto1992,griffiths1972}. Fe is a particularly
informative substituent: it carries a magnetic moment in the V host, and small
additions are known to shift the $\beta_1$--$\beta_2$ plateau and its entropy
\cite{watanabe1982}. A quantitative account of how a single Fe atom alters the
hydrogen solution energy is nevertheless missing, because the effect is small
and easily masked by changes in composition or in the H sublattice.

The structural reference is $\beta_1$-V$_2$H, a body-centred-tetragonal
superstructure of the bcc metal in which H occupies the octahedral $8c$ sites
\cite{noda1986,pauling1989}. Diffraction locates the H at the ideal $8c$
position within experimental resolution \cite{hayashi2007}, and neutron work
shows that the H sublattice itself orders, with a superstructure close to
V$_2$H \cite{cambini1974}; the vibrational spectrum of the same phase places
the H potential in the harmonic regime \cite{hempelmann1987}. The
thermodynamics of dilute H in bcc V is equally well characterised: the partial
molar enthalpy of solution is close to $-0.33$~eV/H at high temperature
\cite{kleppa1974}, in agreement with the earlier $p$--$c$--$T$ work
\cite{langeberg1973}. These data define the reference against which any
alloying effect has to be measured.

First-principles calculations have addressed the individual ingredients.
Hydrogen--hydrogen and hydrogen--defect interactions in V have been mapped with
supercells \cite{ouyang2011,wei2022,jena1985}, formation energies of binary hydrides
have been screened systematically \cite{bourgeois2017,olsson2014,olsson2015}, and the solubility and
diffusivity of H in bcc Fe have been quantified \cite{ngiam2025,hirata2018,kholtobina2020,chen2025}.
For Fe specifically, the local magnetic moment in hydrogenated Fe--V alloys has
been measured \cite{elzain1994,ostrasz1990}, and the moment distribution in
Fe--V solid solutions is known to depend on the local environment
\cite{mirebeau1982}. What these studies do not provide is a controlled
comparison in which the H sublattice, the composition and the lattice metric
are held fixed while only the Fe positions change. Supercell comparisons of
this kind are further complicated by the finite-size convergence of defect
energies \cite{murphy2013} and by the elastic H--H interaction, which is long
ranged in bcc metals \cite{shirley1986,weber1991,blanter1997}.

The present work is built around that controlled comparison. Three 48-atom
cells of composition V$_2$H with two Fe atoms (6.25\% of the metal sublattice)
are constructed on the same H sublattice and the same experimental cell metric;
they differ only in where the two Fe sit. Two site types are geometrically
possible. An A site keeps two axial H at 1.655~\AA\ and has no further H within
2.5~\AA; a B site, displaced in plane, keeps four H at 2.122~\AA\ and no axial
neighbour. The two Fe-containing cells realise the isolated pair (shortest
Fe--Fe contact 6.00~\AA) and the nearest-neighbour pair (2.69~\AA),
respectively. This construction fixes the quantity that earlier work could not
control, and it separates the magnetic, electronic and elastic responses of the
lattice to the same substitutional defect.

The paper is organised as follows. Section~\ref{sec:methods} describes the
calculations and the validation of the structural model.
Section~\ref{sec:results} reports the geometry, the electronic structure, the
solution energy, the site-resolved magnetic state, the charge redistribution
and the local relaxation. Section~\ref{sec:discussion} weighs the three
candidate mechanisms and states the limits of the present cells.

\section{Computational details}\label{sec:methods}
Calculations were performed with \textsc{Quantum ESPRESSO} 7.5
\cite{giannozzi2009,giannozzi2017} using the PBE exchange--correlation
functional \cite{perdew1996} and the projector augmented-wave method
\cite{blochl1994,kresse1999}. Fe and V were described by PAW datasets and H by
an ultrasoft RRKJ dataset from the pslibrary distribution
\cite{dalcorso2014,prandini2018}; the plane-wave cutoffs were 80 and 700~Ry for
the wavefunction and the density, respectively, and the Brillouin zone was
sampled with a $4\times4\times2$ Monkhorst--Pack mesh \cite{monkhorst1976},
which corresponds to 12--14 irreducible points depending on the cell. A
Marzari--Vanderbilt cold smearing of 0.020~Ry (272~meV) was used
\cite{marzari1999}, and all energies quoted below are the corresponding
$F=E-TS$ values. Collinear spin polarisation was included with starting moments
of 2.0, 0.5 and 0.0~$\mu_B$ on Fe, V and H; the self-consistent field was
converged to $10^{-6}$~Ry and the ionic positions were relaxed with BFGS until
the largest force component fell below $2\times10^{-3}$~Ry/bohr. The full
parameter set is collected in Table~S1 of the Supplementary material.

The three production cells contain 48 atoms (32 metal and 16 H) in a
$2\times2\times4$ stacking of bct units, with $a=6.0012$~\AA,
$c=13.2376$~\AA\ and $c/a=1.1029$. The in-plane lattice parameter and the
$c/a$ ratio are the experimental values \cite{noda1986}; the resulting cell
therefore carries the same small compressive strain along $c$ in all three
cases, which cancels in the differences discussed below. Convergence was
monitored on the Fe-free cell and is documented in Table~S2: the
$80\to90$~Ry step and the $k_4\to k_5$ step amount to 0.48 and
0.83~meV/atom, respectively, both inside the 1~meV/atom tolerance adopted
here, whereas the $k_3\to k_4$ step of 1.97~meV/atom shows that
$3\times3\times1$ is not usable. For the Fe-containing cells the
$k_4\to k_6$ change of $E_{\mathrm{sol}}$, i.e.\ the step from the production
$4\times4\times2$ mesh to $6\times6\times4$, is $-2.05$~meV/H, i.e.\
$-0.68$~meV/atom, so the production mesh carries the differences to better
than 1~meV/atom. The $5\times5\times3$ reference of Table~S2 is computed
($E_{\mathrm{tot}}=-6867.750943$~Ry), so that ladder is closed and the
production mesh is retained.

Three checks fix the absolute scale, and they are collected in Table~\ref{tab:validation}.
(i)~A variable-cell relaxation of the 48-atom cell gives $c=3.3794$~\AA,
$2.1\%$ longer than the experimental $c=3.311$~\AA. The experimental metric is
kept throughout, so the cells carry a common compressive strain along $c$ that
cancels in the differences. (ii)~The octahedral $8c$ site gives
$d_{\mathrm{V-H}}=1.655$~\AA, $6\%$ shorter than the $1.77$~\AA\ empirical
half-bond of Pauling \cite{pauling1989}. This contact is a geometric
construction of the ideal $8c$ sublattice rather than a diffraction coordinate
of H, and it is identical in the three cells. (iii)~A 17-atom bcc cell with one
H at the tetrahedral site gives $E_{\mathrm{sol}}=-0.3055$~eV/H, $0.03$~eV above
the calorimetric limiting enthalpy of $-0.332$~eV/H \cite{kleppa1974}. The
finite cell, the ideal tetrahedral site, the neglect of zero-point motion and
the GGA all contribute to this offset; consequently, only differences between
cells of identical construction are interpreted.

Dispersion corrections \cite{grimme2010} and a Hubbard $U$ on the Fe $3d$ shell
\cite{anisimov1997,cococcioni2005} were not applied. Because every quantity
interpreted below is a difference between cells of identical composition and
construction, a correction of this kind enters primarily through the absolute
offset; the residual dependence of the small antiferromagnetic--ferromagnetic
splitting on $U$ is examined separately in Sec.~\ref{sec:discussion}.

\begin{table}[tb]
\centering
\caption{Validation of the structural model against experiment. The production
cells use the experimental $a$ and $c$; the vc-relax values are those of the
48-atom cell relaxed with the present functional.}
\label{tab:validation}
{\footnotesize
\begin{tabular}{lccc}
\toprule
quantity & this work & experiment & note \\
\midrule
$a$ (\AA)            & 3.0006        & 3.002$^{a}$   & $-0.05$\% \\
$c$ (\AA)            & 3.3094        & 3.311$^{a}$   & adopted cell \\
$c$ (\AA), vc-relax  & 3.3794        & 3.311$^{a}$   & $+2.1$\% (GGA) \\
$c/a$                 & 1.1029        & 1.103$^{a}$   & adopted cell \\
$c/a$, vc-relax       & 1.1262        & 1.103$^{a}$   & $+2.1$\% \\
$d_{\mathrm{V-H}}$ (\AA) & 1.655     & 1.76--1.77$^{b}$ & centred O$_z$ \\
$\Delta H_{\mathrm{sol}}$, dilute (eV/H) & $-0.31$ & $-0.332^{c}$ & 17-atom cell \\
O$_z$ sites blocked per Fe & --       & $\approx12^{d}$ & local perturbation \\
\bottomrule
\end{tabular}}
\par\vspace{2pt}
{\footnotesize $^{a}$Ref.~\cite{noda1986} (monoclinic pseudo-tetragonal
metric). $^{b}$Empirical VHV half-bond length \cite{pauling1989}; not a
diffraction coordinate of H. $^{c}$Calorimetric limiting enthalpy of solution
of H in bcc V at 573~K, $-32.0$~kJ/mol H \cite{kleppa1974}; the present cell
is 17~atoms and H sits at the ideal tetrahedral site. $^{d}$O$_z$ sites
blocked per Fe, deduced from the entropy of the $\beta_1\!-\!\beta_2$
transition in V$_{1-y}$Fe$_y$H$_{0.5}$ \cite{watanabe1982}.}
\end{table}

\section{Results and discussion}\label{sec:results}
\subsection{Geometry and H sublattice}
\begin{figure}[h!]
\centering
\includegraphics[width=\textwidth]{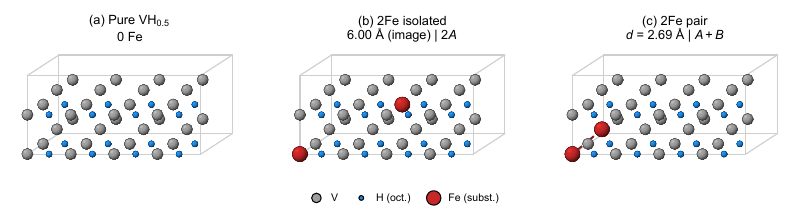}
\caption{Configurations studied. All three cells
($6.0012\times6.0012\times13.2376$~\AA; $2\times2\times4$ bct units,
$c/a=1.1029$) contain 16 interstitial H at identical octahedral coordinates
(M--H $=1.65$~\AA\ along $c$ and 2.12~\AA\ in plane; nearest H--H
$=3.00$~\AA). Only the Fe arrangement differs: (a) Fe-free, (b) isolated
pair, (c) nearest-neighbour pair. The type of each Fe site is given in the
panel: A sites keep two H at 1.655~\AA, B sites have four in-plane H at
2.122~\AA\ and no 1.655~\AA\ neighbour, so the common H sublattice does not
imply a common Fe--H coordination. For the isolated pair the two Fe are
7.86~\AA\ apart within the cell while each has a periodic image at
6.00~\AA; 6.00~\AA\ is the shortest Fe--Fe contact and the quantity that
orders the three cells in what follows. Dashed lines mark the in-cell Fe--Fe
separation.}
\label{fig:configs}
\end{figure}

All cells are built with 16 H at octahedral $8c$ sites
($d_{\mathrm{V-H}}=1.655$~\AA\ along $c$, 2.122~\AA\ in plane, H--H
$\geq 3.00$~\AA), and only the Fe positions differ (Fig.~\ref{fig:configs}).
Two Fe positions are possible in this fixed H sublattice. An A site sits on the
$8c$ column axis and keeps two axial H at 1.655~\AA\ ($n=2$), with no further
H inside 2.5~\AA; a B site is displaced in plane and keeps four H at 2.122~\AA\
($n=4$), with no axial neighbour. Because the H coordinates are frozen in all
three cells, A and B differ only in the Fe--H coordination: a common H frame
therefore does not imply a common local environment, and the two Fe-containing
cells of Fig.~\ref{fig:configs} differ precisely in which of these two site
types is occupied.

\subsection{Electronic structure}
\begin{figure}[h!]
\centering
\includegraphics[width=\textwidth]{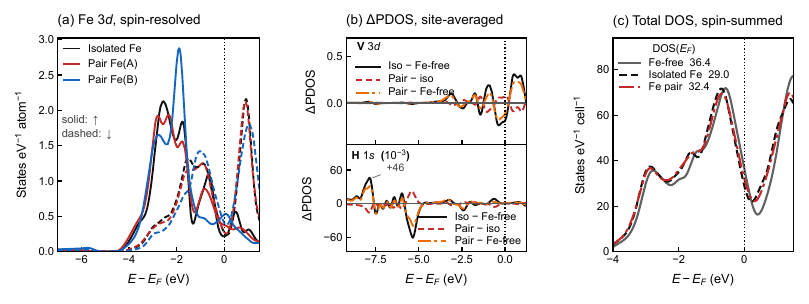}
\caption{Electronic structure of the three projected cells.
(a) Fe $3d$ PDOS, spin-resolved (solid: majority, dashed: minority), for the
isolated Fe and for the two sites of the nearest-neighbour pair; the exchange
splitting of the minority channel grows from the isolated Fe to the pair.
(b) Difference PDOS of the V $3d$ and H $1s$ projections, site-averaged over
the 32~V and the 16~H sites: $\Delta$V $3d$ (top) and $\Delta$H $1s$ (bottom) for
iso$-$Fe-free (black), pair$-$iso (red) and pair$-$Fe-free (orange), on a common
$E-E_F$ axis ($-9.2$ to $+1.25$~eV). $\Delta$V $3d$ is zero below $-4$~eV ($|\Delta|<0.014$, 0.7\% of
the peak) and oscillates within $\pm0.31$~states\,eV$^{-1}$atom$^{-1}$ near
$E_F$, where the weight drops from 1.07 to 0.87 and 0.95.
$\Delta$H $1s$ is bipolar about the $-7.6$~eV main peak ($+46$ at $-7.8$~eV and
$-60$ at $-5.3$~eV, in $10^{-3}$ states\,eV$^{-1}$atom$^{-1}$), the signature of
a rigid 62~meV shift, while its area is conserved to 0.5\%.
(c) Total DOS, spin-summed, near $E_F$; the values at $E_F$ are 36.4, 29.0 and
32.4 states\,eV$^{-1}$\,cell$^{-1}$. Spin channels are summed throughout, so the
Fe-free cell, whose spin-polarised calculation converges to zero moment, is
directly comparable; the $6\times6\times4$
projection mesh is used with no additional broadening or smoothing, and each
spectrum is referred to its own $E_F$
(15.5470, 15.4990 and 15.4950~eV for the Fe-free, isolated-Fe and Fe-pair
cells). The rising edge above $+1.5$~eV is clipped because the number of bands
differs between cells.}
\label{fig:pdos}
\end{figure}

H $1s$ lies 5--8~eV below $E_F$ and is rigid against the Fe arrangement: the
area of its $-7.6$~eV main peak changes by less than 0.5\% and the peak is
displaced by only 62 and 24~meV on going to the isolated-Fe and Fe-pair cells,
i.e.\ a pure re-referencing to $E_F$ (Fig.~\ref{fig:pdos}b). V $3d$, by
contrast, loses 19\% and 12\% of its weight exactly at $E_F$ and dominates the
total DOS there, DOS($E_F$) = 36.4 / 29.0 / 32.4
states\,eV$^{-1}$\,cell$^{-1}$ (Fig.~\ref{fig:pdos}c); the Fe $3d$ weight sits
0.2--0.5~eV higher and reaches 2.9 states\,eV$^{-1}$atom$^{-1}$.

\begin{figure}[h!]
\centering
\includegraphics[width=\textwidth]{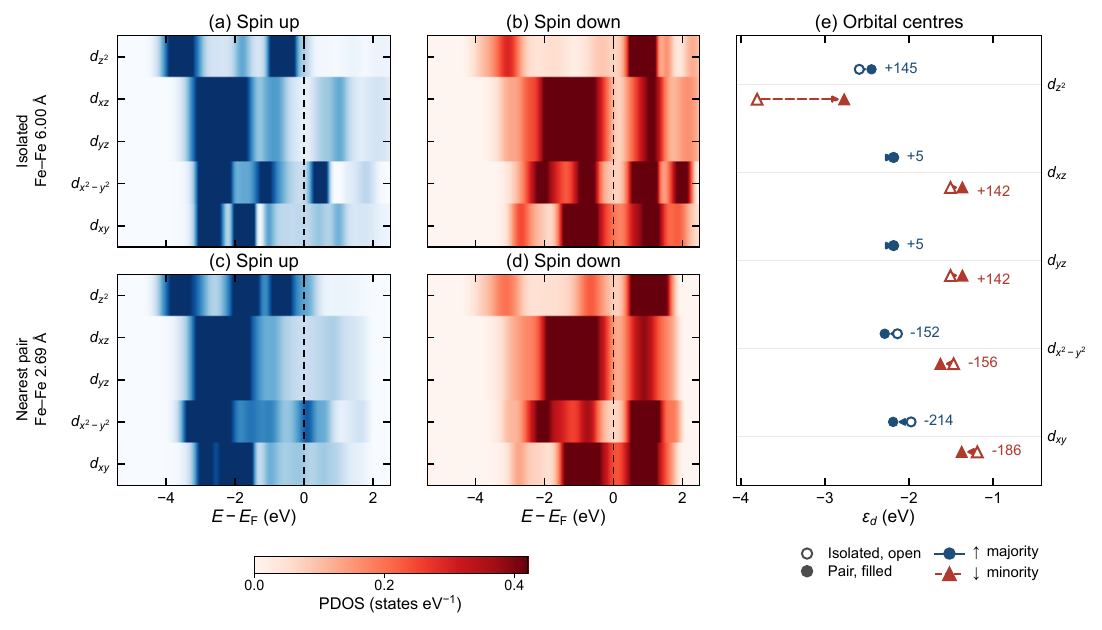}
\caption{Orbital-resolved Fe $3d$ states. Top row, isolated-2Fe cell
(Fe--Fe 6.00~\AA); bottom row, nearest-neighbour pair (2.69~\AA). Fe $3d$ PDOS
resolved into the five real harmonics, summed over the two Fe atoms of each
cell, on a linear colour scale ($0$--$0.42$ states\,eV$^{-1}$) shared by the
four panels; row order follows \textsc{Quantum ESPRESSO} ($d_{z^2}$, $d_{xz}$,
$d_{yz}$, $d_{x^2-y^2}$, $d_{xy}$). (a),(b) Majority and minority spin of the
isolated cell; (c),(d) the same for the pair; the dotted line marks $E_F$.
(e) Occupation-weighted centres $\varepsilon_d$ of the five harmonics for both
spins, circles for majority and triangles for minority spin, open symbols for
the isolated cell and filled symbols for the pair; the connecting arrow gives
$\Delta\varepsilon_d$ in meV. Panels (a)--(d) are the raw $m$-resolved spectra
and (e) is their occupation-weighted summary, so the shifts quoted here can be
traced back to the panels they come from. The response is orbital-selective
and of opposite sign: $+145$ ($d_{z^2}$), $+5$ ($d_{xz}/d_{yz}$), $-152$
($d_{x^2-y^2}$) and $-214$ ($d_{xy}$) for majority spin, and $+142$, $+5$,
$-156$ and $-186$~meV for minority spin. Weighted by their spectral weight
these shifts give the $0.04$~eV majority-centre displacement quoted in the
text; they do not add up arithmetically. The $d_{z^2}$ minority entry is
dashed because its centre is ill-defined (0.54~e occupied, weight spread
towards the low-energy edge) and is not used quantitatively. In the pair the
two Fe are inequivalent (A and B sites, Fig.~\ref{fig:configs}) and the bottom
row is their sum; it is used only to show the shift of the minority channel.
The $d_{xz}$/$d_{yz}$ rows remain identical while $d_{x^2-y^2}$ and $d_{xy}$ do
not, consistent with the four-fold axis at the A site.}
\label{fig:fe3d}
\end{figure}

Projecting onto the individual real harmonics (Fig.~\ref{fig:fe3d}) resolves
the exchange splitting: the majority $d$ peak at $-2.4$~eV is matched by a
minority peak at $+1.2$~eV, i.e.\ $\approx3.6$~eV, and the $d_{xz}$/$d_{yz}$
pair stays degenerate as expected for the four-fold Fe site, while
$d_{x^2-y^2}$ and $d_{xy}$ are resolved separately. In the pair the same five
harmonics survive, but the minority centre moves up by 0.10~eV and the majority
centre down by 0.04~eV, so the centre separation widens by 0.14~eV
(Fig.~\ref{fig:fe3d}e).

\subsection{Hydrogen solution energy}
\begin{figure}[h!]
\centering
\includegraphics[width=\textwidth]{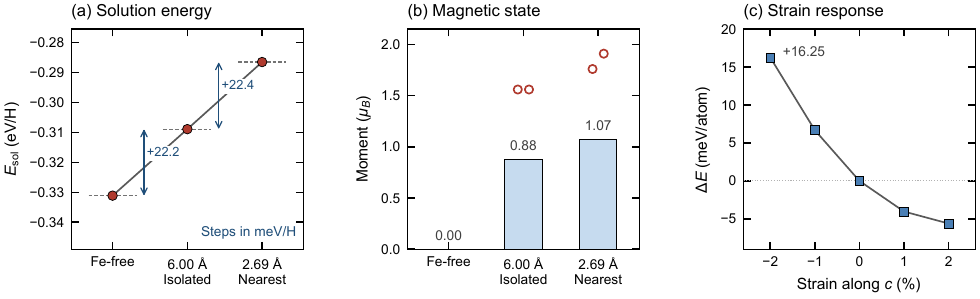}
\caption{Solution energy and magnetic state of the three cells at the
\emph{frozen} ideal geometry (neither host nor H sublattice relaxed), so the
$E_{\mathrm{sol}}$ values are upper bounds; relaxing only the H-containing cell
would lower them by $10.7$~meV/H. (a)~$E_{\mathrm{sol}}$ against the shortest
Fe--Fe contact including periodic images; the two steps, $+22.2$ and
$+22.4$~meV/H, are equal within $0.2$~meV/H. (b)~Total magnetisation per Fe
(bars) and L\"owdin $d$ moment of each distinct Fe site (open circles);
$E_{\mathrm{AFM}}-E_{\mathrm{FM}}$ is $-10.0$ and $+44.7$~meV/cell at 6.00 and
2.69~\AA\ (negative: AFM below FM), i.e.\ $2.8$~meV/H at most, an eighth of one
step, while the
non-magnetic state of the pair lies $291.7$~meV/cell above FM. The Fe-free cell
has no Fe $d$ shell; its spin-polarised solution converges to zero moment
($0.00$~$\mu_B$, no local moment above $0.03$~$\mu_B$), so AFM and NM
comparisons are not defined for it. (c)~Total-energy response of the Fe-free
cell to uniaxial strain along $c$ (production $k$ mesh), referred to
$\varepsilon=0$: $\Delta E=+16.25$, $+6.68$, $-4.03$ and $-5.61$~meV/atom at
$\varepsilon=-2$, $-1$, $+1$ and $+2\%$. The response is strongly asymmetric,
$-2\%$ costing $16.25$~meV/atom while $+2\%$ gains only $5.61$~meV/atom.
$E_{\mathrm{tot}} =
-6867.74800454$, $-7098.21365350$ and $-7098.17403208$~Ry for the Fe-free,
isolated-pair and nearest-pair cells.}
\label{fig:energies}
\end{figure}

$E_{\mathrm{sol}}$ = $-0.3311$ (Fe-free), $-0.3089$ (isolated Fe),
$-0.2865$~eV/H (Fe pair), i.e.\ two steps of $+22.2$ and $+22.4$~meV/H
(Fig.~\ref{fig:energies}a).

The two steps are equal only for the $F=E-TS$ energies: the entropy term is
not identical in the three cells, and using $E=F+TS$ changes the second step by
5.2~meV/H relative to the first. Because that step also changes both the Fe--Fe
distance and the Fe--H coordination, no single-variable attribution is
possible. All energies quoted here are the $F=E-TS$ values printed by the
code. Because neither the host nor the H
sublattice is relaxed, the $E_{\mathrm{sol}}$ quoted here is an upper bound to
the relaxed values. Relaxing only the H-containing cell would lower it by
$10.7$~meV/H on one side of the difference, i.e.\ by an amount of the same
order as the steps themselves, so no one-sided relaxation is applied.

\subsection{Site-resolved magnetic state}
The Fe-free cell converges to a zero moment, $0.00\pm0.03~\mu_B$; the isolated
cell gives 1.556/1.557 and the pair 1.755/1.910~$\mu_B$ per Fe, to be compared
with 2.09~$\mu_B$ of bcc Fe. FM lies 44.7~meV/cell below AFM at 2.69~\AA, while
at 6.00~\AA\ AFM lies only 10.0~meV/cell ($0.6$~meV/H) below FM, a coupling
energy two orders of magnitude smaller than one step; the non-magnetic state of the pair is higher
by 291.7~meV/cell (Fig.~\ref{fig:energies}b). The Fe $d$ L\"owdin moments
follow the same ordering: both A sites of the isolated cell give 1.56~$\mu_B$,
while the pair gives 1.76~$\mu_B$ at A and 1.91~$\mu_B$ at B, so the moment
grows by 0.2--0.35~$\mu_B$ when the shortest Fe--Fe contact falls from 6.00 to
2.69~\AA, and the larger value sits on the B site, which carries no axial H.

\subsection{Charge redistribution and bonding}
\begin{figure}[h!]
\centering
\includegraphics[width=\textwidth]{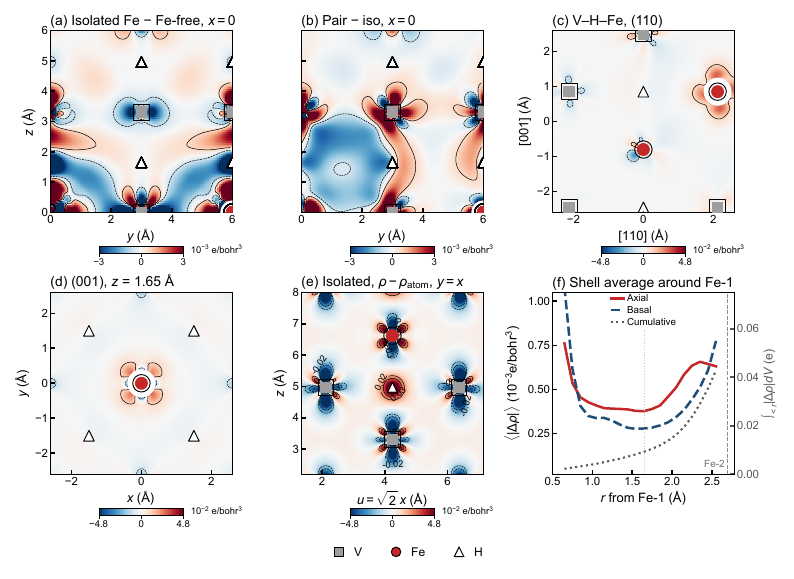}
\caption{Difference of the deformation densities
$\Delta\rho=\rho-\rho_{\rm atom}$ (\texttt{pp.x} \texttt{plot\_num=9}), with
$r<0.4$~\AA\ around every Fe masked (union of all Fe sites, three-dimensional
distance). The atomic reference of Fe moves with the atom, so the masked ring
(about $r<1$~\AA) still contains that term; beyond it the maps are the
self-consistent response, and the lobes of (b)--(d) sit at the Fe $3d$ radial
maximum ($r\approx0.45$--$0.65$~\AA), not at the bond midpoints. Every map
(a)--(e) carries its own colour bar beneath the panel; (a),(b) use the common
scale $\pm3\times10^{-3}$~e\,bohr$^{-3}$ and (c)--(e) the common scale
$\pm4.8\times10^{-2}$~e\,bohr$^{-3}$, so the panels stay directly comparable.
(a),(b)~the same $x=0$ slice, on one colour scale $\pm3\times10^{-3}$~e\,bohr$^{-3}$
(black contours at $\pm20\%$ of it; the scale saturates inside the unscreened Fe
cores, $|\Delta\rho|_{\max}=5.4\times10^{-2}$ in (a) and $2.9\times10^{-2}$ in
(b)): (a)~isolated cell against the Fe-free cell, (b)~pair against the isolated
cell; rms over the masked slice $2.7\times10^{-3}$~(a) and
$1.6\times10^{-3}$~e\,bohr$^{-3}$~(b).
(c),(d)~pair~$-$~isolated, sharing one colour scale covering the full range
($\pm4.8\times10^{-2}$~e\,bohr$^{-3}$): (c)~$(110)$ plane containing the V--H
chain and Fe-2, (d)~$(001)$ plane at $z=1.65$~\AA, through Fe-2 and the four
in-plane H at 2.12~\AA; rms over the masked planes
$4.0\times10^{-3}$~(c) and $3.2\times10^{-3}$~e\,bohr$^{-3}$~(d).
(e)~The deformation density of the isolated cell itself, not differenced between
cells, in the vertical plane $y=x$ through the V--H--Fe column ($u=\sqrt{2}x$,
colour scale as in (c),(d), saturated beyond it; labelled contours at
$\pm0.02$ and $\pm0.03$~e\,bohr$^{-3}$): density piles up around H and is removed
from the metal cores and from both bond midpoints ($-0.015$~e\,bohr$^{-3}$ at
V--H and $-0.010$~e\,bohr$^{-3}$ at Fe--H), while Fe keeps a four-lobe $d$-like
pattern; being an intramolecular quantity, (e) is not to be subtracted from
(a)--(d).
(f)~Shell average of $|\Delta\rho|$ around Fe-1 over unmasked voxels only,
normalised by their true count, resolved into the component along $c$
($|\cos\theta|\geq0.7$, solid) and the basal component
($|\cos\theta|\leq0.3$, dashed); the shell median stays three to five times
below the mean ($0.12$ against $0.39\times10^{-3}$ at $r=1.2$~\AA), i.e.\ a
minority of voxels carries the lobes; the grey dotted curve (right axis) is the
cumulative $\int_{<r}|\Delta\rho|\,dV$, which reaches $0.08$~e at $r=3$~\AA;
vertical lines mark the axial Fe--H contact at $1.66$~\AA\ and the second Fe at
2.69~\AA. Marker key at the bottom: V (grey squares), Fe (red circles), H
(white triangles).
The difference maps are a spatial redistribution of the deformation density and
are not interpreted as a charge transfer.}
\label{fig:charge}
\end{figure}

Total-density differences (Fig.~\ref{fig:charge}) show that bringing the second
Fe from 6.00 to 2.69~\AA\ reorganises the density only in the immediate vicinity
of the two Fe sites: on the same $x=0$ slice the rms difference over the masked
area is $2.7\times10^{-3}$~e\,bohr$^{-3}$ for the isolated cell against the
Fe-free cell and $1.6\times10^{-3}$~e\,bohr$^{-3}$ for the pair against the
isolated cell (Fig.~\ref{fig:charge}a,b), while the $(110)$ and $(001)$ planes
give $4.0$ and $3.2\times10^{-3}$~e\,bohr$^{-3}$ and show the lobes of Fe-2
reaching into the H layer and the V--H chain (Fig.~\ref{fig:charge}c,d). The
shell-averaged $|\Delta\rho|$ (in e\,bohr$^{-3}$) around Fe-1 falls by
$r\approx1.5$~\AA\ to about half of its near-core value along $c$ and to a
quarter of it in the basal plane, reaches a minimum near the midpoint between
the two Fe and rises again towards Fe-2; the residual at $1.5$~\AA\ is oriented
along $c$ (Fig.~\ref{fig:charge}f); the total $|\Delta\rho|$ enclosed within
$3$~\AA\ of Fe-1 is only $0.08$~e. Along the V--H bond the deformation density
changes sign at the same radius and the three profiles coincide within
$3\times10^{-3}$~e\,bohr$^{-3}$ (Table~\ref{tab:bonding}). The deformation
density of the isolated cell itself, cut through the V--H--Fe column
(Fig.~\ref{fig:charge}e), shows the polarity directly: density accumulates
around H and is removed from the metal cores and from both bond midpoints.

\begin{figure}[h!]
\centering
\includegraphics[width=0.9\textwidth]{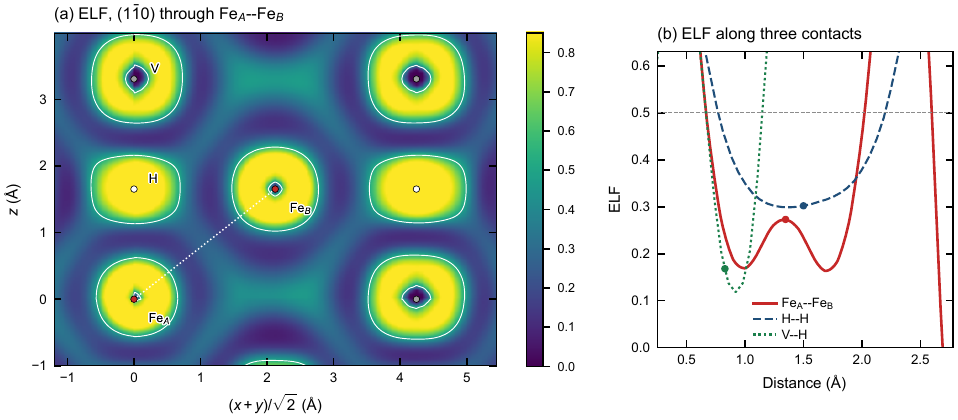}
\caption{Bonding in the 6.25~at.\% pair cell. (a)~ELF in the $(1\bar{1}0)$ plane
that contains Fe$_\mathrm{A}$, Fe$_\mathrm{B}$ ($2.69$~\AA) and the $c$ axis;
white line, ELF $=0.5$; V, the axial H at $1.66$~\AA\ above Fe$_\mathrm{A}$ and
the two Fe are marked. (b)~ELF along Fe$_\mathrm{A}$--Fe$_\mathrm{B}$ (red),
along the shortest H--H contact of $3.00$~\AA\ (blue) and along a V--H bond of
$1.66$~\AA\ (green); dots mark the bond midpoints and the dashed line is
ELF $=0.5$. The map uses a colour scale of $0$--$0.85$; the profiles are
sampled every $0.01$~\AA\ along the full line joining the two atoms and are
plotted from $0.25$ to $2.78$~\AA, i.e.\ outside the atomic cores. Away from
the atomic cores the ELF stays below $0.5$ on all three lines: the Fe--Fe
profile falls to $0.17$ beside each Fe and peaks at only $0.27$ at the
midpoint, the H--H profile has a minimum of $0.30$ at its midpoint rather than a
bond maximum, and the V--H midpoint lies at $0.17$. Metal--H midpoints lie at
$0.15$--$0.17$. No closed shell is therefore shared along any of these
contacts; the H $1s$ states stay polarised and non-covalently bound to the
metal.}
\label{fig:bonding}
\end{figure}

The electron localization function (ELF), dimensionless and bounded by
$0$--$1$ \cite{becke1990,silvi1994} and widely used for transition-metal
compounds \cite{kohout2002}, keeps a polarised, non-covalent V--H
contact at 1.655~\AA\ (metal--H midpoints 0.15--0.17) and never reaches 0.5
between the two Fe atoms of the pair, where it peaks at 0.27 along the
2.69~\AA\ line; across the 3.00~\AA\ H--H contact the ELF passes through a
minimum of 0.30 at the midpoint instead of a bond maximum
(Figs.~\ref{fig:bonding}a,b). The excess density inside a 1.2~\AA\ sphere
around H is 0.023--0.025~e in every cell (Table~\ref{tab:bonding}). Only
deformation-density differences and the ELF are used; no Bader or other
absolute atomic charges are quoted, because the PAW reconstruction makes such
partitions depend on the chosen integration radii \cite{tang2009,henkelman2006},
and the differences above are already referenced to the same atomic densities
in every cell. Density differences were evaluated for all three 6.25~at.\%
cells.

\begin{table}[tb]
\centering
\caption{Deformation-density metrics along the V--H bond (V at
$6,6,6.62$~\AA\ to H at $6,6,4.96$~\AA, geometrically identical in the three
cells): value at 0.95~\AA\ from V, radius of the sign change, and excess density
integrated inside a 1.2~\AA\ sphere around H. Across the three cells
$\Delta\rho(0.95~\text{\AA})$ and $r_0$ agree to $2\times10^{-4}$~e\,bohr$^{-3}$ and
0.01~\AA, while $\Delta Q_{r<1.2\text{\AA}}$ spans 0.023--0.025~e (8\%), so no
Fe-induced change of the V--H bond is resolved.}
\label{tab:bonding}
\begin{tabular}{lccc}
\toprule
cell & $\Delta\rho(0.95~\text{\AA})$ (e\,bohr$^{-3}$) & $r_0$ (\AA) & $\Delta Q_{r<1.2\text{\AA}}$ (e) \\
\midrule
Fe-free       & $-0.0085$ & 1.04 & 0.024 \\
isolated pair & $-0.0085$ & 1.04 & 0.025 \\
nearest pair  & $-0.0083$ & 1.04 & 0.023 \\
\bottomrule
\end{tabular}
\end{table}

\subsection{Local relaxation}
\begin{figure}[h!]
\centering
\includegraphics[width=\textwidth]{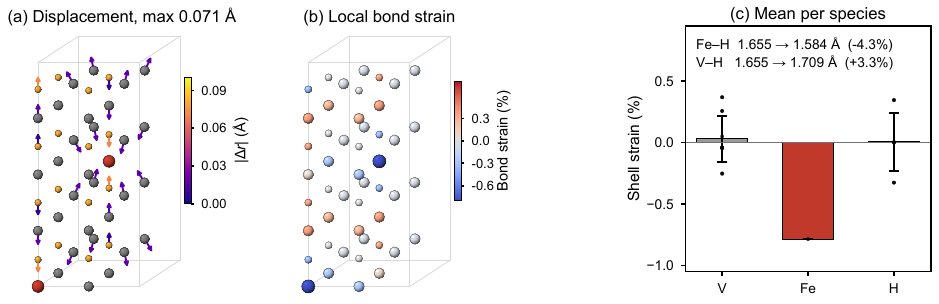}
\caption{Relaxation of the isolated-2Fe cell (Fe--Fe $6.00$~\AA), measured from
the ideal $8c$ construction of Figs.~\ref{fig:pdos}--\ref{fig:bonding} to the
BFGS-converged geometry at the fixed experimental cell, i.e.\ only the ions are
relaxed while $a$ and $c$ are held.
(a)~Atomic displacements; the arrows give the direction and have a fixed
length, the colour gives $|\Delta r|$ (maximum $0.071$~\AA). (b)~The same atoms
coloured by the local bond strain, defined as the average of $(d-d_0)/d_0$
over the 3.6~\AA\ shell. (c)~Shell strain averaged per species, individual
atoms shown as dots, with the bond-resolved changes annotated. The
perturbation is confined to the H atoms capping Fe axially: each shifts by
0.07~\AA\ towards Fe, so Fe--H contracts by $4.3\%$ while V--H stretches by
$3.3\%$; no bond is broken or formed.}
\label{fig:relax}
\end{figure}

The relaxation is small in amplitude but strongly anisotropic
(Fig.~\ref{fig:relax}). Measured from the ideal $8c$ construction used in
Figs.~\ref{fig:pdos}--\ref{fig:bonding}, the largest atomic displacement is
0.071~\AA\ and is carried by the four H atoms that cap the two Fe atoms
axially; the Fe atoms themselves do not move, their site symmetry fixing them.
Each capping H shifts by 0.07~\AA\ towards Fe, so that the Fe--H contact
contracts from 1.655 to 1.584~\AA\ ($-4.3\%$) while the V--H bond on its far
side stretches from 1.655 to 1.709~\AA\ ($+3.3\%$): the proton sits off the
ideal $8c$ midpoint, polarised towards the $3d$ metal. Averaged over the
3.6~\AA\ shell this is a shell strain of $-0.79\%$ at Fe and of $+0.03\%$ and
$+0.01\%$ at V and H, i.e.\ the distortion is confined to the first Fe--H shell
and does not propagate into the lattice. The solution energies quoted above are
still evaluated at the frozen geometry and are therefore an upper bound to the
relaxed values; zero-point corrections are \pend{relax series}.

\section{Discussion}\label{sec:discussion}
Three candidate mechanisms carry different weight in the two steps.
(i)~\emph{Fe $3d$--H $1s$ hybridisation.} H $1s$ lies 5--8~eV below $E_F$ and
its projection is the same in all three cells, so this channel cannot by itself
produce a 22~meV/H step; it can act only through the axial Fe--H contact at
1.655~\AA.
(ii)~\emph{Exchange splitting.} The $d$ channels are separated by
$\approx3.6$~eV and the Fe moment grows from 1.56 to 1.76/1.91~$\mu_B$ as the
Fe--Fe distance falls from 6.00 to 2.69~\AA. The magnetic energy, however, is
44.7~meV/cell, i.e.\ 2.8~meV/H, only an eighth of one step, and it falls to
0.6~meV/H at 6.00~\AA; magnetism therefore tracks the approach of the two Fe without driving
it.
(iii)~\emph{Local elastic distortion.} The relaxation is confined to the four H
that cap Fe axially: Fe--H contracts by 4.3\%, V--H stretches by 3.3\%, and the
shell strain at Fe reaches $-0.79\%$ while V and H stay below 0.05\%. Of the three,
the elastic term is the only one whose magnitude can reach the observed steps,
and even here the comparison is one of scale rather than a decomposition of the
relaxed energies:
the Fe-free cell costs 16.25~meV/atom at $-2\%$ along $c$, i.e.\ about
49~meV per V$_2$H unit, so a few-percent compressive strain of the first
Fe--H shell has the right order of magnitude, whereas the magnetic term supplies
at most 2.8~meV/H. Because the three terms are not independent---the same
axial H carries the hybridisation, the moment and the strain---this identifies
a dominant channel rather than a unique decomposition.

The composition $y=0.0625$ lies within the bcc solid solution of Fe in V,
and the entropy of the $\beta_1$--$\beta_2$ transition in V$_{1-y}$Fe$_y$H$_{0.5}$
has been read as blocking of the order of ten octahedral sites per Fe
(Table~\ref{tab:validation}) \cite{watanabe1982}. A perturbation confined to
the first Fe--H shell, as found here, is the microscopic counterpart of that
count: it explains why a small Fe content shifts the plateau without
destroying the V$_2$H sublattice. The same local picture is consistent with the
hydride embrittlement and fracture behaviour reported for V alloys
\cite{torres2002}, where the failure path follows the hydride--matrix interface
rather than the bulk; the underlying impurity-weakening mechanism is the one
established for H in transition metals by first-principles fracture
calculations \cite{jiang2004}.

The absolute $E_{\mathrm{sol}}$ carries a 0.03~eV offset from the GGA and the
finite cell, and the $c$ axis is the experimental one, 2.1\% shorter than the
GGA value, so a common residual stress is present and cancels in the
differences. Because the strain response of the Fe-free cell is strongly
asymmetric ($-2\%$ costs 16.25~meV/atom while $+2\%$ gains only
5.61~meV/atom), the two steps should \emph{not} shift uniformly under a uniform
expansion of $c$: the pair step, which involves the Fe--Fe contact, is predicted
to be the more strain-sensitive of the two. We therefore state this as a
hypothesis to be tested by a strain series, not as a result of the present
cells.

Two limitations follow from the construction. First, the Fe content is fixed at
6.25\% of the metal sublattice, so the most dilute arrangement available in the
48-atom cell (6.00~\AA) is used as a proxy for the dilute limit, not as an
extrapolation in $y$, and
each ordered cell samples a single local environment; a disordered alloy would
require an ensemble average of the kind represented by special quasirandom
structures \cite{zunger1990}, so the composition dependence of the two steps
remains open. Second, the
$3d$ shell is treated at the GGA level, whereas GGA+$U$ is known to change the
relative stability of oxidation states in transition-metal compounds
\cite{wang2006}. The Fe moment in the V host is
itinerant (1.56--1.91~$\mu_B$), which supports the delocalised description, but
the antiferromagnetic--ferromagnetic splitting of 44.7~meV/cell is small enough
that a Hubbard $U$ could redistribute it \pend{U sensitivity, 2--4 eV, after
\texttt{zpe} and \texttt{pure\_k5x5x3}}. The strain coefficients and the
smearing sensitivity are being closed in the same series \pend{sigma test at
0.010 Ry}. All statements above are therefore made within the model defined in
Sec.~\ref{sec:methods}: PBE, collinear spins, frozen ideal $8c$ geometry and a
single 0.020~Ry cold-smearing width.

\section{Conclusions}
\begin{samepage}
\begin{enumerate}
\item With one identical H sublattice, 6.25\% Fe on the metal sublattice raises
the solution energy $F=E-TS$ from $-0.3311$ to $-0.2865$~eV/H in two steps
of about $+22$~meV/H each.
\item The two steps are equal only under $F=E-TS$; with $E=F+TS$ they differ by
5.2~meV/H, so the equality is not a distance law.
\item The Fe moment is site-resolved and grows as Fe--Fe shortens: 1.56
(isolated) $\to$ 1.76/1.91~$\mu_B$ (pair).
\item Collinear coupling is significant only at 2.69~\AA\ (44.7~meV/cell) and
falls to 10~meV/cell at 6.00~\AA.
\item The Fe perturbation is local and anisotropic in both deformation density
and ELF; there is no evidence of covalent H--H bonding (ELF midpoint 0.30,
below the 0.5 closed-shell value); the frozen-geometry V--H bond metric is unchanged within 2\% (Table~\ref{tab:bonding}), while ionic relaxation stretches that bond by 3.3\%.
\end{enumerate}
\end{samepage}

\section*{CRediT authorship contribution statement}
\textbf{Xin Xiao:} Conceptualization, Methodology, Software, Validation,
Formal analysis, Investigation, Visualization, Writing -- original draft,
Writing -- review \& editing.

\section*{Declaration of competing interest}
The author declares that he has no known competing financial interests or
personal relationships that could have appeared to influence the work reported
in this paper.

\section*{Data availability}
The Quantum ESPRESSO inputs, the relaxed structures and the post-processing
scripts that support the findings of this study are available from the
corresponding author on reasonable request.

\end{document}